\documentclass[10pt,conference]{IEEEtran}
\IEEEoverridecommandlockouts

\usepackage[numbers,sort&compress]{natbib}

\usepackage{amsmath,amssymb,amsfonts}
\usepackage{algorithmic}
\usepackage{graphicx}
\usepackage{textcomp}
\usepackage{xcolor}
\usepackage{url}
\usepackage{xspace}
\usepackage{booktabs}
\usepackage{array}
\usepackage{listings}
\usepackage{placeins}

\newcolumntype{L}[1]{>{\raggedright\arraybackslash}p{#1}}
\newcommand{\qgramrowrule}{%
  \noalign{\vskip 1pt{\color{qgramgray!30}\hrule height 0.2pt}\vskip 1pt}%
}
\usepackage{tikz}
\usetikzlibrary{arrows.meta,calc,fit,positioning}
\usepackage[hidelinks]{hyperref}
\usepackage[capitalise,noabbrev]{cleveref}
\hypersetup{
    colorlinks=true,
}

\definecolor{qgramblue}{HTML}{2F5D8C}
\definecolor{qgramgreen}{HTML}{3F7E5B}
\definecolor{qgramorange}{HTML}{9B6A2D}
\definecolor{qgramgray}{HTML}{4F5B66}
\definecolor{gray}{rgb}{0.5,0.5,0.5}
\definecolor{mauve}{rgb}{0.57,0.37,0.43}
\definecolor{webgreen}{rgb}{0,0.5,0}

\newcommand{\tool}{QGram\xspace}
\newcommand{\qasm}{OpenQASM\xspace}

\newcommand{\code}[1]{\texttt{#1}}
\newcommand{\rqueue}[1]{RQ#1\xspace}
\newcommand{\ruleid}[1]{\begingroup\tiny\urlstyle{tt}\url{#1}\endgroup}

\usepackage{listings}%
\lstdefinelanguage{json}{
  morestring=[b]",
  showstringspaces=false,
  breaklines=true,
  sensitive=false
}

\makeatletter
\long\def\lst@makecaption#1#2{%
  \vskip\abovecaptionskip
  \sbox\@tempboxa{#1: #2}%
  \ifdim \wd\@tempboxa >\hsize
    #1: #2\par
  \else
    \hb@xt@\hsize{\hfil\box\@tempboxa\hfil}%
  \fi
  \vskip\belowcaptionskip}
\makeatother

\crefname{lstlisting}{Listing}{Listings}
\Crefname{lstlisting}{Listing}{Listings}

\def\BibTeX{{\rm B\kern-.05em{\sc i\kern-.025em b}\kern-.08em
    T\kern-.1667em\lower.7ex\hbox{E}\kern-.125emX}}

\begin{document}
\bstctlcite{qgram:bibliography-style}

\title{QGram: Grammar-Backed Static Analysis of Quantum Circuits}

\author{
\IEEEauthorblockN{
Daniel Fortunato\IEEEauthorrefmark{1},
Karim Ali\IEEEauthorrefmark{2},
João Paulo Fernandes\IEEEauthorrefmark{3},
José Campos\IEEEauthorrefmark{1}\IEEEauthorrefmark{4},
Rui Abreu\IEEEauthorrefmark{1}\IEEEauthorrefmark{5}
}
\IEEEauthorblockA{
\IEEEauthorrefmark{1}Faculdade de Engenharia, Universidade do Porto, Porto, Portugal\quad\texttt{up202200549@edu.fe.up.pt}\\
\IEEEauthorrefmark{2}New York University Abu Dhabi, Abu Dhabi, United Arab Emirates\quad\texttt{karim.ali@nyu.edu}\\
\IEEEauthorrefmark{3}Universidade do Algarve, Faro, Portugal\quad\texttt{jpsfernandes@ualg.pt}\\
\IEEEauthorrefmark{4}LASIGE, Faculdade de Ciências, Universidade de Lisboa, Lisboa\quad\texttt{jcmc@fe.up.pt}\\
\IEEEauthorrefmark{5}INESC-ID, Lisboa, Portugal\quad\texttt{rma@fe.up.pt}
}
}

\maketitle

\begin{abstract}
Quantum circuits can contain subtle errors involving measurements, resets, and dependencies that are difficult to identify before execution. We present \tool, a static analyzer for supported \qasm circuits produced by different frameworks. \tool uses a grammar to build event traces that track qubit status, classical storage, and dependencies across operations, enabling rules to report warnings with supporting evidence. To the best of our knowledge, it is the first \qasm static analyzer to report warnings for measurements whose dependency partners are used later and resets with live dependency partners. We evaluate \tool on 29 Ground Truth programs, 3,077 MQT Bench circuits, and 691 LintQ exports. On reviewed samples of 94 MQT circuits and 87 LintQ exports, native rules achieve an F1 of 1.0 for warning conditions. On the evaluated exports, every warning had a counterpart across tools for the four comparable rules that LintQ rates as high precision. For the three medium-precision rules, manual review of the unmatched warnings identified 31 true positives reported only by \tool and 19 false positives reported only by LintQ. \tool's native warnings revealed that a half-adder overwrote its output and led us to identify swapped controls in a teleportation circuit. These examples show that \tool's rules can expose defects directly or help developers locate them. \tool typically generates the trace and evaluates its rules in under a second, with a median total time of 0.90 s for MQT circuits and 0.14 s for LintQ exports.
\end{abstract}

\section{Introduction}

Quantum software is evolving from small-scale, illustrative implementations towards increasingly complex applications developed, compiled, and executed using rapidly evolving software frameworks. Developers use frameworks such as Qiskit~\cite{aleksandrowiczQiskitOpensourceFramework2019}, Cirq~\cite{developersCirq2025}, and PennyLane~\cite{bergholmPennyLaneAutomaticDifferentiation2022b} to construct quantum circuits, compile them for specific target backends, and execute them on simulators or cloud-accessible quantum hardware. 

Validating quantum programs prior to execution remains challenging. Unlike classical programs, quantum programs generally produce probabilistic measurement outcomes rather than deterministic outputs. Moreover, because measurement alters the quantum state, developers cannot freely inspect intermediate states during execution as they can in classical programs. 
Consequently, developers often rely on repeated executions, statistical assertions, and carefully designed test inputs to distinguish expected probabilistic variation from faulty behavior~\cite{huangStatisticalAssertionsValidating2019, liProjectionbasedRuntimeAssertions2020,aliAssessingEffectivenessInput2021}. These challenges are particularly significant because empirical bug-taxonomy studies show that quantum software defects frequently involve circuit-level concepts, including qubits, gates, measurements, classical registers, and interactions with execution backends~\cite{luoComprehensiveStudyBug2022, paltenghiBugsQuantumComputing2022}. This motivates the need for fast analysis techniques that reason about circuit behavior before simulation or execution on quantum hardware.

Researchers have proposed several techniques to address the challenges of testing quantum programs. Coverage-guided testing~\cite{aliAssessingEffectivenessInput2021} generates inputs that exercise quantum-specific behaviors, whereas differential testing~\cite{wangQDiffDifferentialTesting2021} compares program outputs across compilers or software stacks. Metamorphic testing~\cite{paltenghiMorphQMetamorphicTesting2022, abreuMetamorphicTestingOracle2022} checks whether semantics are preserved under valid program transformations, while mutation testing~\cite{mendiluzeMuskitMutationAnalysis2021,fortunatoMutationTestingQuantum2022} estimates whether a test suite can expose injected faults. Property-based testing frameworks such as QuCheck~\cite{pontolilloQuCheckPropertybasedTesting2025} additionally allow developers to specify properties, generate quantum inputs, express preconditions, and evaluate assertions over executed Qiskit programs.

Although these testing techniques help validate quantum programs, they commonly rely on circuit execution, state simulation, or input--output relations that serve as test oracles. To reduce this reliance on execution-based validation,
static analysis~\cite{cousotAbstractInterpretation1996, ayewahUsingStaticAnalysis2008,doJustintimeStaticAnalysis2017} provides a complementary approach by inspecting programs before execution and identifying potentially suspicious patterns without requiring simulation or access to quantum hardware.

Quantum static analyzers examine both framework programs and circuit representations. LintQ~\cite{paltenghiLintQStaticAnalysis2023} checks measurement, gate, and register patterns in Qiskit programs, while QChecker~\cite{zhaoQCheckerDetectingBugs2023} detects Qiskit bug patterns from syntax and calls. At the circuit level, QStatic~\cite{behlerStaticAnalysisTransformation2025,qstaticRepository} detects patterns and supports refactoring, but its released workflow requires srcML-marked input, making analysis of large datasets impractical without an automated converter. QCPG~\cite{kaulUniformRepresentationClassical2023} models quantum and classical dataflow and identifies operations that do not affect measurements. 

We present \tool, a grammar-backed static analyzer that directly parses supported \qasm circuits and tracks qubit state, classical storage, and dependency groups across operations. It uses this state to report measurements whose dependency partners are used later and resets with live dependency partners, together with trace evidence for each warning.

\Cref{lst:intro-reset-dep} illustrates the reset warning in the circuit we use throughout the paper. The \code{cx} gate on line~4 entangles \code{q[0]} and \code{q[1]}. Line~5 then resets \code{q[1]}, while \code{q[0]} remains live, undergoes another gate on line~6, and is measured on line~8. A local syntax check sees a legal reset. By tracking the dependency between the two qubits, \tool can warn that the reset may discard information while \code{q[0]} still contributes to the output.

\begin{lstlisting}[caption={An OpenQASM 3~\cite{OpenQASM3Broader} quantum circuit with a suspicious reset operation on an entangled qubit.}, label={lst:intro-reset-dep}]
qubit[2] q;
bit[2] c;
h q[0];
cx q[0], q[1]; // entanglement of q[0] and q[1]
reset q[1]; // suspicious reset operation on q[1]
h q[0];
h q[1];
c[0] = measure q[0];
c[1] = measure q[1];
\end{lstlisting}

\tool uses \qasm~\cite{crossOpenQuantumAssembly2017,OpenQASM3Broader}, a machine-independent circuit language, to apply the same analysis to supported circuits produced by different frameworks~\cite{aleksandrowiczQiskitOpensourceFramework2019,developersCirq2025,bergholmPennyLaneAutomaticDifferentiation2022b}. \tool builds on two design elements: an \qasm grammar and an event trace constructed from that grammar. The grammar covers declarations, indexed operands, gate definitions, gate calls, measurements, resets, barriers, and simple classical control. \tool uses this grammar to normalize quantum programs into an abstract syntax tree (AST), then lowers the tree to an event trace. Each trace event records the source location, operands, operation metadata, effects, and the state before and after the operation, including live qubits, measured qubits, collapsed qubits, classical storage, gate definitions, and dependency groups. \tool applies native rules to these traces to reason about quantum-specific problems that are hard to express from local syntax alone, while LintQ-compatible rules support comparison.

We make three contributions. First, we present a grammar-backed analysis of supported \qasm circuits using ordered event traces whose state snapshots track qubit lifetimes, measurements, classical storage, and dependencies. Second, to the best of our knowledge, \tool is the first \qasm static analyzer to report warnings for measurements whose dependency partners are used later and resets with live dependency partners. Its native rules also report terminal dependency groups containing measured and unresolved qubits and refine established checks using trace-state information. Third, we evaluate \tool on Ground Truth programs, MQT Bench~\cite{quetschlichMQTBenchBenchmarking2023} circuits, and LintQ~\cite{paltenghiLintQStaticAnalysis2023} exports, measuring analysis cost, LintQ compatibility, native-rule performance against labeled references, and warning distributions. On reviewed MQT and LintQ samples, native rules achieve an F1 of 1.0 for warning conditions. Two LintQ exports illustrate their practical value: warnings reveal the cause of an output error in one and draw attention to a teleportation defect in the other. Across the seven LintQ-compatible rules, 91.3\% of warning comparisons matched. Manual review of the 50 unmatched warnings identified 31 \tool true positives missed by LintQ and 19 LintQ false positives. Together, these findings show that \tool extends \qasm static analysis with dependency-aware diagnostics, helps uncover defects, and improves on LintQ for some checks in the evaluated exports.

\section{Circuit-Level Quantum Program Analysis}

Quantum program analyses can inspect different representations of the same program. Framework analyzers see high-level circuit construction, backend choices, and classical control flow. Circuit analyzers see the gates, measurements, resets, registers, and conditions that remain after the circuit is built. This paper studies the latter: static checks over circuit representations before simulation or hardware execution.

\subsection{Quantum Circuits and Measurement}

Circuit-based quantum programs describe computations as ordered operations over qubits. Gates transform qubit states, and gates that act on several qubits can make later operations on one qubit depend on the state of another. A circuit produces classical information through measurement, which stores observed outcomes in classical bits~\cite{nielsenQuantumComputationQuantum2010}. 

\Cref{lst:intro-reset-dep} illustrates why these operations must be interpreted in order. The circuit first prepares and relates two qubits, resets one qubit while its partner remains live, applies later gates, and then measures both qubits. Measurement changes the state available to later operations, and reset starts a new qubit lifetime from a known state~\cite{miranskyyTestingDebuggingQuantum2021}. A checker can therefore look for suspicious patterns such as repeated measurement, gates after measurement, classical control before the relevant measurement, or reset while related qubits remain live.

\subsection{\qasm as a Circuit Representation}

\qasm is a quantum assembly language for describing quantum circuits. \qasm 2~\cite{crossOpenQuantumAssembly2017} represents circuits with declarations, gates, measurements, resets, and classical bits, while \qasm 3~\cite{OpenQASM3Broader} extends the language with richer classical computation, timing, and control constructs.

Frameworks such as Qiskit~\cite{aleksandrowiczQiskitOpensourceFramework2019}, Cirq~\cite{developersCirq2025}, and PennyLane~\cite{bergholmPennyLaneAutomaticDifferentiation2022b} export circuits to \qasm or related assembly representations before simulation, compilation, or hardware execution. This makes \qasm a useful representation for checks that apply after circuit construction and independently of the framework that produced the circuit. At the same time, \qasm does not record framework calls, ignored return values, backend configuration, or how helper functions constructed the circuit. An \qasm checker therefore reasons over the final quantum circuit operations and their order.

\subsection{Static Analysis for Quantum Programs}

Static analysis~\cite{cousotAbstractInterpretation1996} inspects a program representation without executing the program. Classical software tools use this idea to find defects before tests or deployments~\cite{ayewahUsingStaticAnalysis2008,doJustintimeStaticAnalysis2017}. For quantum programs, the same early feedback is valuable because executions are probabilistic and often require simulation or hardware access. Static checks complement testing rather than replace it: they identify suspicious program facts that still require validation, triage, or dynamic evidence~\cite{kallingaljoshyValidatingStaticWarnings2021}.

Existing quantum static analyzers examine both framework programs and circuit representations. LintQ~\cite{paltenghiLintQStaticAnalysis2023} and QChecker~\cite{zhaoQCheckerDetectingBugs2023} detect patterns in Qiskit programs, while QSmell~\cite{qihongchenSmellyEightEmpirical2023} identifies code smells using circuit and source information. QStatic~\cite{behlerStaticAnalysisTransformation2025,qstaticRepository} analyzes operation order in srcML-marked \qasm for pattern detection and refactoring, and QCPG~\cite{kaulUniformRepresentationClassical2023} models quantum and classical dataflow in a property graph. \tool parses supported \qasm circuits and records measurement, classical-storage, and dependency facts in an ordered event trace. Its rules use these facts to flag patterns such as a reset with live dependency partners. These tools provide complementary views of quantum programs, and we use LintQ as a comparison baseline for \qasm-observable rules.

\subsection{Grammar-Guided Testing and Analysis}

Classical grammar-based testing uses a language grammar to create or mutate inputs that remain syntactically valid. The grammar defines the legal tokens and productions of a language, so the test generator explores programs, protocol messages, file formats, or compiler inputs without producing mostly invalid strings~\cite{zellerFuzzingBook2019}. The key benefit is structure: the generator works over parse trees rather than raw characters, preserving validity while changing meaningful program elements.

The same structure also supports program analysis. A parser maps source text into typed nodes that preserve program order, operands, scopes, and control constructs. Analyses then reason about declarations, uses, and state changes over the program structure recovered by the parser~\cite{nielsonPrinciplesProgramAnalysis2004}. QGram follows this second use of grammar. It uses the \qasm grammar to recover circuit operations and builds the event traces that drive its static rules.

\section{Grammar-Backed Trace Analysis}

\tool is built around a grammar-backed trace representation. The grammar defines the supported \qasm constructs, the parser identifies them in the input program, and the trace records them as ordered events with analysis state. This design lets static rules reason about circuit behavior from normalized events and state snapshots.

\begin{figure*}[!t]
\centering
\resizebox{0.98\textwidth}{!}{%
\begin{tikzpicture}[
  font=\sffamily\scriptsize,
  file/.style={
    draw=qgramgray!70,
    fill=qgramgray!6,
    rounded corners=2pt,
    thick,
    align=left,
    text width=2.12cm,
    minimum height=1.36cm,
    inner sep=4pt
  },
  spec/.style={
    draw=qgramblue!65,
    fill=qgramblue!7,
    rounded corners=2pt,
    thick,
    align=left,
    text width=2.25cm,
    minimum height=1.14cm,
    inner sep=4pt
  },
  action/.style={
    draw=qgramblue!75,
    fill=qgramblue!8,
    rounded corners=6pt,
    thick,
    align=center,
    text width=2.0cm,
    minimum height=0.74cm,
    inner sep=4pt
  },
  output/.style={
    draw=qgramgreen!70!black,
    fill=qgramgreen!9,
    rounded corners=2pt,
    thick,
    align=left,
    text width=2.12cm,
    minimum height=1.36cm,
    inner sep=4pt
  },
  flow/.style={
    -{Latex[length=2.2mm,width=1.6mm]},
    thick,
    draw=qgramblue!75
  },
  flowlabel/.style={
    midway,
    above,
    yshift=0.05cm,
    font=\sffamily\tiny,
    text=qgramgray,
    fill=white,
    inner xsep=1pt,
    inner ysep=0.4pt
  },
  supportflow/.style={
    -{Latex[length=2.0mm,width=1.4mm]},
    thick,
    draw=qgramorange!82
  }
]
\node[file] (qasmfile) at (-0.95,0) {\textbf{\qasm File}\\[-1pt]
  {\ttfamily\tiny OPENQASM 3.0;}\\
  {\ttfamily\tiny qubit[2] q;}\\
  {\ttfamily\tiny cx q[0], q[1];}\\
  {\ttfamily\tiny c[0] = measure q[0];}};

\node[spec] (grammar) at (3.0,1.55) {\textbf{QGram Grammar}\\[-1pt]
  {\tiny statements, operands, gates, measurements, resets}};
\node[action] (parser) at (3.0,0) {\textbf{Parser}\\normalization};

\node[action] (builder) at (6.4,0) {\textbf{Trace Builder}\\state snapshots};

\node[file, text width=2.7cm, minimum height=1.55cm] (trace) at (9.75,0) {\textbf{Event Trace}\\[-1pt]
  {\tiny ordered events}\\
  {\ttfamily\tiny state\_before/state\_after}\\
  {\tiny dependency groups}};

\node[spec] (catalog) at (13.3,1.55) {\textbf{Rule Catalog}\\[-1pt]
  {\ttfamily\tiny R-GATE-AFTER-MEASURE}\\
  {\ttfamily\tiny R-DOUBLE-MEASURE}\\
  {\ttfamily\tiny R-OUTPUT-}\\[-1pt]
  {\ttfamily\tiny IRRELEVANT-OP}\\[-1pt]
  {\ttfamily\tiny ...}};
\node[action] (engine) at (13.3,0) {\textbf{Rule Engine}\\evidence checks};

\node[output] (warnings) at (17.75,0) {\textbf{Warning File}\\[-1pt]
  {\ttfamily\tiny rule\_id}\\
  {\ttfamily\tiny source location}\\
  {\ttfamily\tiny severity}\\
  {\ttfamily\tiny structured evidence}};

\foreach \n in {qasmfile,grammar,trace,catalog,warnings} {
  \draw[draw=qgramgray!65, fill=white, rounded corners=0.3pt]
    ($(\n.north east)+(-0.22,0)$) -- (\n.north east) --
    ($(\n.north east)+(0,-0.22)$) -- cycle;
}

\draw[flow] (qasmfile) -- node[flowlabel,pos=0.38] {QASM} (parser);
\draw[supportflow] (grammar.south) -- node[right,font=\sffamily\tiny,text=qgramorange!85!black] {syntax} (parser.north);
\draw[flow] (parser) -- node[flowlabel] {AST} (builder);
\draw[flow] (builder) -- node[flowlabel] {trace} (trace);
\draw[flow] (trace) -- node[flowlabel] {trace} (engine);
\draw[supportflow] (catalog.south) -- node[right,font=\sffamily\tiny,text=qgramorange!85!black] {rules} (engine.north);
\draw[flow] (engine) -- node[flowlabel,pos=0.67] {warnings} (warnings);

\node[
  fit=(grammar)(parser)(builder)(trace)(catalog)(engine),
  draw=qgramblue!35,
  rounded corners=3pt,
  inner xsep=9pt,
  inner ysep=8pt,
  label={[anchor=north west,font=\sffamily\scriptsize\bfseries,text=qgramblue]north west:\tool}
] {};

\end{tikzpicture}
}
\caption{\tool workflow. The grammar and rule catalog feed the parser, trace builder, and rule engine, which turn the input circuit into evidence-backed warnings.}
\label{fig:workflow}
\end{figure*}
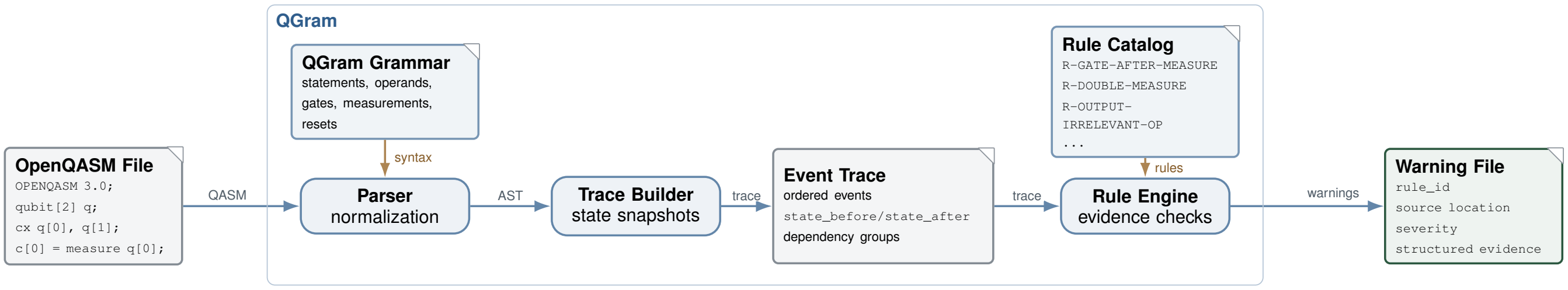

\subsection{Workflow}

\tool analyzes an input \qasm program by turning the final circuit representation into an ordered trace of circuit events. \Cref{fig:workflow} shows the workflow. \tool parses the program with its grammar, normalizes the parsed statements into an AST, lowers the AST into an event trace, and applies static rules over that trace. The output is a warning file that records rule identifiers, source locations, severity levels, and structured evidence.

The trace is the central analysis artifact in this workflow. It separates syntax recovery from rule evaluation: the parser establishes which circuit operations exist, while the trace records how those operations affect qubits, classical bits, measurements, resets, and dependency groups.

\subsection{Parsing \qasm into Circuit Statements}

\tool implements its \qasm grammar with Lark~\cite{larkParser}. Lark keeps the grammar separate from AST transformation and provides source metadata. The grammar covers an \qasm 2/3 subset rather than a complete implementation of either language. This subset was sufficient to analyze the 3,077 MQT circuits and 691 LintQ exports in our evaluation; general loops, subroutines, and timing or calibration constructs remain unsupported. It includes the constructs needed to analyze circuit behavior: version and include statements, quantum and classical declarations, input declarations, qubit operands, gate definitions, opaque gate declarations, gate calls, measurements, resets, barriers, and simple condition blocks. This grammar makes circuit syntax explicit and gives \tool enough structure to derive circuit-specific facts about measurement, reset, readout, and dependency behavior. \Cref{lst:qgram-grammar} shows the grammar excerpt for the main executable circuit statements.

\begin{lstlisting}[caption={Excerpt of \tool's grammar for quantum circuits.},label={lst:qgram-grammar}]
statement: quantum_decl
         | classical_decl
         | gate_call
         | measure_assign
         | reset
         | barrier
         | if_block

quantum_decl: "qubit" width? IDENT ";"
            | "qreg" IDENT width ";"

measure_assign: operand "=" "measure" operand ";"
gate_call: IDENT param_list? operand_list? ";"
\end{lstlisting}

The Lark parser converts an \qasm circuit into AST nodes. Each AST node stores the fields required by the trace builder, keeping concrete syntax separate from trace construction.

\subsection{Building Event Traces}

\subsubsection{Events}

The trace builder lowers AST nodes into an ordered event sequence. Each event records the operation kind, source line, operands, and operation metadata. In \Cref{lst:intro-reset-dep}, lines~1--2 emit \code{QALLOC} and \code{CALLOC} events, lines~3--4 and lines~6--7 emit \code{GATE} events, line~5 emits a \code{RESET} event, and lines~8--9 emit \code{MEASURE} events. Input declarations emit \code{INPUT}, local and opaque gate definitions emit \code{GATEDEF}, and barriers emit \code{BARRIER}. The \code{IF\_START} and \code{IF\_END} events mark the beginning and end of a classical-control region. At the end of the circuit, \tool emits synthetic \code{QDEALLOC} and \code{CDEALLOC} events for the circuit's declared qubits and classical bits.

\subsubsection{State Snapshots}

Each event carries two snapshots, \code{state\_before} and \code{state\_after}, which record the analysis state immediately before and after the event. The state tracks live, measured, and collapsed qubits; classical storage and inputs; gate definitions; and dependency groups. A gate that may relate qubits merges their dependency groups, while \code{SWAP} exchanges their membership in those groups. Measurement records the measured qubit and any destination classical bit while retaining the dependency groups. Reset clears the qubit's measurement status and removes it from its group. Synthetic deallocation removes qubits from the live state and dependency groups. Rules inspect these snapshots to identify warning conditions and record supporting evidence.

In \Cref{lst:intro-reset-dep}, the \code{cx} operation at line~4 places \code{q[0]} and \code{q[1]} in the same dependency group, represented as \code{q0} and \code{q1} in the trace. Before the reset at line~5, \code{state\_before} records both qubits as live members of this group. In \code{state\_after}, the group no longer appears: \code{q1} has been removed, and \tool does not store single-qubit groups. The reset rule uses the earlier state to report \code{q0} as a live dependency partner and records its later use as additional evidence.

\section{Trace-Based Static Rules}
\label{sec:rules}

\tool applies two rule families to its event traces. \textit{Native rules} include adaptations of previously reported circuit patterns and diagnostics based on dependency state, such as resets with live dependency partners. \textit{LintQ-compatible rules} implement selected LintQ conditions observable in \qasm, enabling a warning-level comparison on exported circuits~\cite{paltenghiLintQStaticAnalysis2023}.

\subsection{Rule Interface}
\label{sec:rules-interface}

The rule engine passes the ordered event sequence to each enabled rule. Each rule selects the information needed for its condition, such as event kinds, operands, or state snapshots, and may relate events across the trace to identify later qubit use. When a condition is met, the rule reports a warning with its identifier, severity, relevant evidence, and a source location when available.

\subsection{Implemented Rules}
\label{sec:rules-types}

\subsubsection{Rule Catalog}

Prior quantum bug taxonomies identify issues that can be grouped into framework-level and circuit-level categories~\cite{zhaoIdentifyingBugPatterns2021,paltenghiBugsQuantumComputing2022,luoComprehensiveStudyBug2022}. Framework-level categories include API misuse, backend configuration, and circuit-construction mistakes that may disappear when a circuit is translated to \qasm. Circuit-level categories involve measurements, gates, registers, classical control, resources, and readout behavior. \tool targets circuit-level concerns reported in these taxonomies that remain visible in \qasm traces, including measurement and readout behavior, post-measurement state use, classical-control dataflow, resource and register shape, and dependency cleanup. \tool also reports structural diagnostics for malformed or imprecise circuit representations.

\Cref{tab:rules-catalog} groups \tool's rules by diagnostic category and summarizes their identifiers, conditions, and supporting trace facts. It distinguishes native rules from the LintQ-compatible rules used for comparison with LintQ and indicates how their conditions relate where applicable~\cite{paltenghiLintQStaticAnalysis2023}.

\begin{table*}[!t]
\caption{QGram rule catalog. The table groups rules by diagnostic category, separates native rules from LintQ-compatible rules, summarizes the conditions each rule checks, and lists the trace evidence each rule uses. Relationships compare corresponding circuit conditions and include informational findings.}
\label{tab:rules-catalog}
\centering
\scriptsize
\setlength{\tabcolsep}{2pt}
\renewcommand{\arraystretch}{1.05}
\begin{tabular}{@{}L{0.24\textwidth}L{0.24\textwidth}L{0.26\textwidth}L{0.17\textwidth}@{}}
\toprule
Rule(s) & Origin and Relation & Conditions Checked & Trace Evidence \\
\midrule

\multicolumn{4}{@{}l}{\textit{Measurement/readout}} \\
\midrule
\ruleid{R-DOUBLE-MEASURE}
& QGram native rule; overlaps \ruleid{ql-double-measurement}
& Repeated measurement without possible intervening meaningful activity or reset.
& First measurement event, measured set, reset-aware state \\
\qgramrowrule
\ruleid{R-MEASURE-IDLE-QUBIT}
& QGram native rule; superset of \ruleid{ql-constant-classic-bit}
& Measurement without definite meaningful activity since allocation or reset; conditional-only activity yields an informational record.
& Measured qubit, gate activity, and branch context \\
\qgramrowrule
\ruleid{R-CLASSICAL-BIT-REUSE-COLLISION}
& QGram native rule; no LintQ-compatible counterpart
& Different qubits write to the same classical bit.
& Classical target, current qubit, previous writer \\
\qgramrowrule
\ruleid{ql-double-measurement}; \ruleid{ql-constant-classic-bit}
& LintQ-compatible rules; mirror QASM-observable LintQ conditions
& Direct repeated measurement and idle measured-qubit conditions.
& Local event order and prior gate activity \\

\midrule
\multicolumn{4}{@{}l}{\textit{Post-measurement state use}} \\
\midrule
\ruleid{R-GATE-AFTER-MEASURE}
& QGram native rule; overlaps \ruleid{ql-operation-after-measurement} and \newline \ruleid{ql-operation-after-measurement-general}
& Gate applied after measurement and before reset, with no possible later readout path.
& Measured-qubit state, reset history, and later-readout paths \\
\qgramrowrule
\ruleid{ql-operation-after-measurement}; \newline \ruleid{ql-operation-after-measurement-general}
& LintQ-compatible rules; mirror QASM-observable LintQ conditions
& Direct and general operation-after-measurement conditions.
& Previous measurement events and event order \\

\midrule
\multicolumn{4}{@{}l}{\textit{Classical-control dataflow}} \\
\midrule
\ruleid{R-CONDITIONAL-USES-UNMEASURED-BIT}
& QGram native rule; overlaps \ruleid{ql-conditional-without-measurement}
& A condition reads a classical bit not assigned by measurement or input before the condition.
& Condition bits and assignment analysis \\
\qgramrowrule
\ruleid{ql-conditional-without-measurement}
& LintQ-compatible rule; mirrors a QASM-observable LintQ condition
& Conditional operation appears before any measurement in the circuit.
& Conditional event and prior measurement existence \\

\midrule
\multicolumn{4}{@{}l}{\textit{Resource/register shape}} \\
\midrule
\ruleid{R-INSUFFICIENT-CLASSICAL-BITS}
& QGram native rule; overlaps \ruleid{ql-unmeasurable-qubits}
& Qubit count exceeds declared classical-bit count in a circuit with measurements (informational).
& Qubit and classical-bit counts, partial-readout and ancilla context \\
\qgramrowrule
\ruleid{R-UNUSED-QUBIT}
& QGram native rule; overlaps \ruleid{ql-oversized-circuit} at circuit level
& Declared qubit is never touched after allocation.
& Declaration metadata and unused/touched counts \\
\qgramrowrule
\ruleid{ql-unmeasurable-qubits}; \ruleid{ql-oversized-circuit}
& LintQ-compatible rules; mirror QASM-observable LintQ conditions
& Raw qubit/classical capacity mismatch and all-unused-circuit conditions.
& Declared storage and modeled qubit use \\

\midrule
\multicolumn{4}{@{}l}{\textit{Dependency cleanup}} \\
\midrule
\ruleid{R-MEASURE-ENTANGLED-PARTNER-USED}
& QGram native rule; no LintQ-compatible counterpart
& Measurement of one qubit while a live, unmeasured dependency partner is used later.
& Dependency pairs/groups and future gate use \\
\qgramrowrule
\ruleid{R-RESET-WITH-LIVE-DEPENDENCIES}
& QGram native rule; no LintQ-compatible counterpart
& Reset of a qubit while dependency-linked partner qubits remain live.
& Live partners, dependency groups, later-use scan \\
\qgramrowrule
\ruleid{R-UNRESOLVED-DEPENDENCY-GROUP-AT-END}
& QGram native rule; no LintQ-compatible counterpart
& Terminal dependency group contains measured output members and unresolved members.
& QDEALLOC event, terminal group, measured/unresolved members \\
\qgramrowrule
\ruleid{R-OUTPUT-IRRELEVANT-OP}
& QGram native rule; no LintQ-compatible counterpart
& Gate effect does not reach later measured outputs.
& Later measured outputs, touched qubits \\

\midrule
\multicolumn{4}{@{}l}{\textit{\qasm structure and operands}} \\
\midrule
\ruleid{R-BUILTIN-GATE-ARITY-MISMATCH}; \ruleid{R-CUSTOM-GATE-ARITY-MISMATCH}; \ruleid{R-UNKNOWN-GATE}
& QGram native rule; no LintQ-compatible counterpart
& Gate is unresolved or called with operands or parameters that do not match its signature.
& Gate catalog, local definitions, event analysis \\
\qgramrowrule
\ruleid{R-DUPLICATE-CLASSICAL-REGISTER}; \ruleid{R-DUPLICATE-GATE-DEFINITION}; \ruleid{R-DUPLICATE-INPUT}; \ruleid{R-DUPLICATE-QUBIT-REGISTER}
& QGram native rule; no LintQ-compatible counterpart
& Register, input, or local gate declaration repeats an earlier name.
& Declaration event and prior declaration state \\
\qgramrowrule
\ruleid{R-CLASSICAL-INDEX-OUT-OF-BOUNDS}; \ruleid{R-QUBIT-INDEX-OUT-OF-BOUNDS}; \ruleid{R-USE-MISSING-QUBIT}; \ruleid{R-USE-MISSING-CLASSICAL}
& QGram native rule; no LintQ-compatible counterpart
& Operation references a missing, non-live, or out-of-bounds quantum or classical operand.
& Operand metadata, register state, missing-operand analysis \\
\qgramrowrule
\ruleid{R-WHOLE-REGISTER-OPERAND}
& QGram native rule; no LintQ-compatible counterpart
& Operation uses a whole-register operand rather than an indexed qubit or bit.
& Operand and register metadata \\

\bottomrule
\end{tabular}
\end{table*}

\subsubsection{Native Rules}

Native rules use the \code{R-*} identifiers and implement \tool's trace-based diagnostics. Several address circuit-level concerns reported in prior bug taxonomies~\cite{zhaoIdentifyingBugPatterns2021,paltenghiBugsQuantumComputing2022,luoComprehensiveStudyBug2022} and examined by LintQ~\cite{paltenghiLintQStaticAnalysis2023}, including repeated measurement, post-measurement gates, classical control, insufficient classical storage, unused qubits, and output relevance. \tool uses additional trace-state information to refine these checks: it reports repeated measurements without intervening meaningful activity or reset and flags post-measurement gates before reset when no later readout path is observed. For classical control, \tool checks whether the specific condition bit was assigned by measurement or input, whereas LintQ's corresponding check looks for any earlier measurement. For capacity gaps, \tool adds context on partial readout and likely ancilla or work qubits; for output relevance, it identifies operations without an observed dependency path to later measured outputs.

The bug taxonomy of Zhao et al. identifies measurement-related errors and unsafe uncomputation as quantum programming concerns~\cite{zhaoIdentifyingBugPatterns2021}. Static entanglement analysis builds graphs for Q\# programs~\cite{xiaStaticEntanglementAnalysis2023}, while QMon monitors circuit execution~\cite{maQMonMonitoringExecution2025}. To the best of our knowledge, \tool is the first \qasm static analyzer to flag measurements whose dependency partners are used later and resets with live dependency partners. \tool also reports dependency groups that still contain both measured and unresolved qubits at the end of a circuit.

\subsubsection{LintQ-Compatible Rules}\label{sec:rules-lintq}

LintQ-compatible rules provide the baseline for comparison with LintQ~\cite{paltenghiLintQStaticAnalysis2023}. We use its public implementation~\cite{paltenghiLintQRepository2024} as the source of truth because it contains rules beyond those described in the paper. We assessed its 31 entries against the information available in \tool's traces and implemented counterparts for seven warning rules and \code{ql-qc-size}, a metric that counts qubits and classical bits. These counterparts are designed to reproduce the corresponding LintQ behavior observable in \qasm.

The \code{ql-*} rules use LintQ's names and share the native rules' event trace; both families can be enabled together. In \Cref{tab:rules-catalog}, \textit{overlap} means that the rules share some cases, but each also reports cases the other does not; a \textit{superset} covers all comparable cases of its counterpart and additional ones. For example, the LintQ-compatible \code{ql-operation-after-measurement} reports a nonconditional gate directly after measurement on the same qubit. \tool's native \code{R-GATE-AFTER-MEASURE} additionally checks whether post-measurement activity may influence a later readout. Using later-readout information makes \code{R-GATE-AFTER-MEASURE} more selective: it suppresses findings for operations with an identified path to a later measurement, avoiding warnings on operations that may contribute to an output. It can also report conditional gates that \code{ql-operation-after-measurement} excludes. The remaining LintQ rules require information absent from the circuit, such as framework API calls, ignored return values, or backend configuration, and are excluded from the compatibility set.

\subsection{Warning Evidence}
\label{sec:warning-evidence}

Each warning contains a rule identifier, title, message, severity, record type, event ID and source line when available, and an \code{evidence} object containing the trace facts that support the finding. \tool uses three severity levels---\code{info}, \code{warning}, and \code{error}---and some rules adjust severity according to the evidence. These fields help developers prioritize and inspect each warning.

In the \Cref{lst:intro-reset-dep} example, the reset at line~5 triggers \code{R-RESET-WITH-LIVE-DEPENDENCIES} because the snapshot records the unmeasured reset qubit \code{q1} and its live partner \code{q0} in the same dependency group. \tool assigns the warning \code{error} severity, and the warning excerpt in \Cref{lst:warning-evidence} identifies the reset qubit, live partner, and dependency group. It also records \code{q0}'s later use as additional evidence.

\begin{lstlisting}[
  language=json,
  caption={Warning evidence excerpt for the reset in
  \Cref{lst:intro-reset-dep}.},
  label={lst:warning-evidence}
]
{ "rule_id": "R-RESET-WITH-LIVE-DEPENDENCIES",
  "line": 5,
  "evidence": {
    "reset_qubit": "q1",
    "live_dependency_partners": ["q0"],
    "later_used_partners": ["q0"],
    "dependency_groups_before": [["q0", "q1"]] } }
\end{lstlisting}

\FloatBarrier
\section{Evaluation Design}

\subsection{Research Questions (RQs)}

\noindent\textbf{\rqueue{1}: How efficiently does \tool generate traces and run rules on \qasm circuits?} 

\noindent\textbf{\rqueue{2}: To what extent does \tool's compatibility mode reproduce results from selected \qasm-observable LintQ analyses?}

\noindent\textbf{\rqueue{3}: How accurately does \tool detect native warning patterns in \qasm circuits on labeled subjects?}

\noindent\textbf{\rqueue{4}: What native warning patterns does \tool report, and how often do they appear, on benchmark and exported quantum circuits?} 

The remainder of this section defines the subject selection, experimental setup, and procedures used to answer these RQs.

\subsection{Evaluated Subjects}

We use three subject sets with different roles. The Ground Truth set contains 29 small \qasm programs from the \tool repository, with expected warnings covering its 23 native rules. Some warning types are tested by multiple programs, and some programs allow additional warnings. This set provides a regression oracle for rule implementation~\cite{muraliFuzzSlicePruningFalse2024,amannSystematicEvaluationStatic2019}.

The second subject set is MQT Bench~\cite{quetschlichMQTBenchBenchmarking2023}, a benchmark suite providing scalable \qasm circuits for quantum software and design automation and commonly used in quantum software studies~\cite{fortunatoProbabilisticConditionDecision2026,sunSparQSimSimulatingScalable2026,leontevaComparativeBenchmarkingUtilityScale2025,liDSABRESABREStyleRouter2026,maQMonMonitoringExecution2025,usandizagaQuantumCircuitMutants2025,fortzRobustMutationAnalysis2026}. We use 3,155 circuits generated without a target machine, spanning different algorithms and sizes from 2 to 90 qubits. The median circuit size is 28 qubits, and the 95th percentile is 84 qubits. \tool generates traces for 3,088 circuits and completes native-rule analysis for 3,077 of those traces.

The third subject set comes from LintQ's collection of Qiskit programs~\cite{paltenghiLintQStaticAnalysis2023}. The LintQ study reports 7,568 programs, while the public directory we imported contains 7,569. We select 1,452 files with a single identifiable circuit construction at module scope and attempt to export their circuits, yielding 931 \qasm circuits. Of these, 699 have an identified source circuit and an operation map. Manual review excludes eight exports that omit source operations or capture an incomplete circuit, leaving 691 for comparison and native-rule evaluation. The retained circuits have a median of 2 declared qubits, a 95th percentile of 7, and a maximum of 128.

\subsection{Experimental Setup}

We run the \tool analyses on a Windows 11 Pro machine with an 11th Gen Intel Core i7-1165G7 processor (2.80~GHz, 4~physical cores, 8~logical processors) and 16~GB of RAM.

\subsection{Evaluation Procedure}

We use the same analysis pipeline for all subject sets. First, \tool parses the \qasm circuit, builds an event trace, and records trace and runtime metadata. Second, we run either the native \code{R-*} rules or the LintQ-compatible \code{ql-*} rules over the generated trace.

To answer \rqueue{1}, we measure completion and runtime for trace generation and rule execution, applying a 30-minute timeout to each stage. Trace-generation time includes parsing the circuit, building the trace, and writing it to disk; rule-pass time includes loading the trace, evaluating the rules, and writing the output. We use available measurements from completed runs and report trace sizes, event counts, and timeouts at each stage.

For \rqueue{2}, we match LintQ source warnings to \tool warnings on exports for the seven \code{ql-*} warning rules in \Cref{tab:rules-catalog} using operation maps, register aliases, and operand overlap. Expanded or repeated operations can yield several matches per warning. We count each matched pair or unmatched warning as one comparison and report the percentage matched. We manually check unmatched warnings against source and export and report \code{ql-qc-size} separately.

To answer \rqueue{3}, we evaluate \tool's native \code{R-*} rules on labeled subjects. We classify reported warnings as true positives (TPs) or false positives (FPs), and missed warnings as false negatives (FNs). For the 29 Ground Truth programs, we compare \tool's output with the expected warning targets and allow explicitly declared side-effect warnings. For MQT Bench and LintQ exports, we manually review stratified samples of the eligible programs~\cite{Sampling2012,baltesSamplingSoftwareEngineering2021}. We stratify by qubit count, warning status, and diagnostic category, additionally using algorithm family for MQT and gate count for LintQ. For rules reported in at most five eligible programs, the samples include all those programs; each sample covers every rule that emits warnings in its dataset.

We compute a sample-size target~\cite{Sampling2012,baltesSamplingSoftwareEngineering2021} for each sampled subject set using a finite-population correction for a proportion under simple random sampling: \[ n_{\mathrm{target}} = \left\lceil \frac{N z^2 p(1-p)}{(N-1)e^2 + z^2 p(1-p)} \right\rceil . \] Here, $N$ is the number of eligible programs, $z=1.96$ corresponds to 95\% confidence, $e=0.10$ is the desired margin of error, and $p=0.5$ maximizes the variance term $p(1-p)$ when the proportion is unknown. This calculation gives sample-size targets of 94 MQT programs and 85 LintQ exports. We select 94 MQT programs and 87 LintQ exports using stratification and, for LintQ, additional selection for rule coverage.

The main author reviews each sampled circuit, its trace, warnings, and metadata, consulting the Python source for LintQ exports. GPT-5.5~\cite{openaiUsingGPT55_2026} helps organize evidence and suggest interpretations. The main author assigns the reference labels. GPT-6 Astra~\cite{openaiUsingGPT6Astra_2026} and Claude Fable 5.1~\cite{anthropic2026claudefable51} independently check every sampled circuit against the rule criteria and record their assessments before seeing \tool's warnings. Neither model receives the author's labels. A second author independently reviews 10 MQT circuits and 10 LintQ exports. Following studies of model and human judgments~\cite{ahmedManualAnnotation2025,wangLLMJudgeSoftwareEngineering2025}, we compare each reviewer's decisions with the reference labels. We report precision, recall, and F1 by dataset and rule, computed as $TP/(TP+FP)$, $TP/(TP+FN)$, and $2 \cdot precision \cdot recall/(precision + recall)$, respectively~\cite{arztFlowDroidPreciseContext2014,paltenghiLintQStaticAnalysis2023}.

To answer \rqueue{4}, we summarize \tool's native \code{R-*} warning records by dataset, rule, and diagnostic category for the evaluated MQT circuits and LintQ exports. Unlike \rqueue{3}, this analysis does not assign correctness labels; it describes the types and frequencies of the emitted warnings.

\section{Results}\label{sec:results}

\subsection{Trace and Rule Runtime}

\begin{figure}[!htbp]
  \centering
  \includegraphics[width=\linewidth]{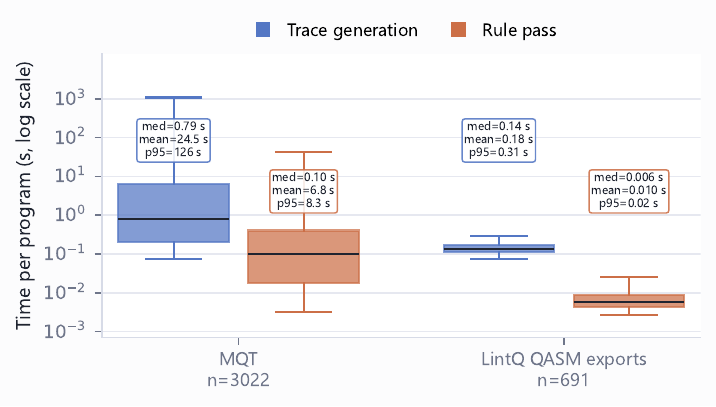}
  \caption{Trace generation and rule pass runtime for subjects with complete timing.}
  \label{fig:rq1-runtime-breakdown}
\end{figure}

\Cref{fig:rq1-runtime-breakdown} reports trace generation and rule pass times for 3,022 MQT circuits and 691 LintQ exports with measurements for both stages. On MQT, trace generation timed out on 67 circuits, and rule execution timed out on 11. For 56 successfully generated traces, the timing metadata was missing at the checkpoint and could not be recovered from the saved traces. The median trace generation and rule pass times are 787.6~ms and 100.1~ms, with 95th percentiles of 125.8~s and 8.3~s, respectively. For LintQ exports, the median times are 135.0~ms and 5.7~ms, with 95th percentiles of 314.1~ms and 15.3~ms, respectively.

Trace generation accounts for 78.3\% of the aggregate trace generation and rule pass time on MQT. Trace writing accounts for 64.3\% of trace generation time, while trace loading accounts for 82.6\% of rule pass time among the 2,931 circuits with detailed rule-pass timings. For example, \code{vqe\_two\_local\_alg\_62} has 5,921~gates and generates a 333.3~MiB trace with 6,232 events in 29.3~min. Its rule pass takes 11.3~s, mostly to load the trace. Median trace size and event count are 2.95~MiB and 285 for MQT, and 28.2~KiB and 12 for LintQ exports.

\FloatBarrier

\noindent\textbf{\rqueue{1}: \tool has practical median runtime, but trace
materialization is the scalability bottleneck. Rule evaluation remains comparatively inexpensive
once traces are available.}

\subsection{LintQ Compatibility}

\Cref{tab:rq2-lintq-compatibility} reports 522 matched pairs out of 572 comparisons (91.3\%) across the 691 retained exports. For the four rules that LintQ tags as \code{high} precision, every warning had a counterpart after mapping, yielding 241 matched pairs. All 50 unmatched warnings came from the three \code{medium}-precision rules. Manual review identified 19 LintQ FPs and 31 \tool TPs that LintQ missed. The \code{ql-constant-classic-bit} rule accounted for all 19 FPs and 28 of the 31 misses. The remaining three were one \code{ql-unmeasurable-qubits} warning and two \code{ql-oversized-circuit} warnings. In these reviewed cases, \tool avoids warnings that LintQ reports incorrectly and identifies warning patterns LintQ misses.

\begin{table}[!htbp]
\caption{Matched source--export warning pairs and unmatched warnings by rule.}
\label{tab:rq2-lintq-compatibility}
\centering
\scriptsize
\setlength{\tabcolsep}{0pt}
\begin{tabular}{@{}L{0.46\linewidth}@{\hspace{3pt}}l@{\hspace{6pt}}r@{\hspace{6pt}}r@{\hspace{6pt}}r@{}}
\toprule
Rule & Precision & Matched & LintQ FP & QGram TP \\
\midrule
\ruleid{ql-unmeasurable-qubits} & \code{medium} & 220 & 0 & 1 \\
\ruleid{ql-operation-after-measurement-general} & \code{high} & 160 & 0 & 0 \\
\ruleid{ql-constant-classic-bit} & \code{medium} & 54 & 19 & 28 \\
\ruleid{ql-operation-after-measurement} & \code{high} & 58 & 0 & 0 \\
\ruleid{ql-conditional-without-measurement} & \code{high} & 21 & 0 & 0 \\
\ruleid{ql-oversized-circuit} & \code{medium} & 7 & 0 & 2 \\
\ruleid{ql-double-measurement} & \code{high} & 2 & 0 & 0 \\
\bottomrule
\end{tabular}
\vspace{-5pt}
\end{table}
\FloatBarrier

LintQ also provides the \code{ql-qc-size} metric, which reports the number of qubits and classical bits in a circuit and is tagged \code{low} precision. \tool records these counts and matches LintQ for 689 of the 691 comparison candidate circuits. In the two remaining cases, manual review found that \tool reported the correct circuit size.

\noindent\textbf{\rqueue{2}: After mapping, 91.3\% of warning comparisons matched. Every warning for the four rules LintQ tags as \code{high} precision had a counterpart. All 50 unmatched warnings came from the three \code{medium}-precision rules.}

\subsection{Native Rules Accuracy}

\begin{table}[!t]
\centering
\caption{Reviewed native-rule warning records by dataset. All are TPs; no FPs or FNs were identified.}\label{tab:rq3-rule-accuracy}
\small
\setlength{\tabcolsep}{3pt}
\begin{tabular}{@{}lrr@{}}
\toprule
Rule & MQT & LintQ \\
\midrule
\ruleid{R-OUTPUT-IRRELEVANT-OP} & 148 & 14 \\
\ruleid{R-UNRESOLVED-DEPENDENCY-GROUP-AT-END} & 19 & 13 \\
\ruleid{R-MEASURE-ENTANGLED-PARTNER-USED} & 24 & 31 \\
\ruleid{R-MEASURE-IDLE-QUBIT} & 8 & 13 \\
\ruleid{R-INSUFFICIENT-CLASSICAL-BITS} & 18 & 16 \\
\ruleid{R-CLASSICAL-BIT-REUSE-COLLISION} & 0 & 11 \\
\ruleid{R-CONDITIONAL-USES-UNMEASURED-BIT} & 0 & 13 \\
\ruleid{R-USE-MISSING-CLASSICAL} & 0 & 15 \\
\ruleid{R-UNUSED-QUBIT} & 0 & 2 \\
\ruleid{R-RESET-WITH-LIVE-DEPENDENCIES} & 0 & 1 \\
\ruleid{R-DOUBLE-MEASURE} & 0 & 2 \\
\ruleid{R-GATE-AFTER-MEASURE} & 0 & 2 \\
\midrule
\textbf{Total} & \textbf{217} & \textbf{133} \\
\bottomrule
\end{tabular}
\vspace{-8pt}
\end{table}

On Ground Truth, \tool detects all 29 expected warning targets across 29 programs and reports four additional warnings explicitly allowed by the reference. The author review labels all 217 warnings from 94 sampled MQT programs and all 133 warnings from 87 sampled LintQ exports as TPs, with no FPs or FNs identified in either sample. Precision, recall, and F1 are therefore 1.0 for both reviewed samples. GPT-6 Astra and Claude Fable 5.1 each agree with the main author on all 350 warning labels. The second author independently identifies all 24 warning conditions in the 20 reviewed programs, agreeing with the main author's labels. \Cref{tab:rq3-rule-accuracy} breaks down the reviewed warning records by rule and dataset; these records come from five native rules on MQT and twelve on LintQ.

\noindent\textbf{\rqueue{3}: \tool detects all expected Ground Truth targets and achieves F1 of 1.0 on the reviewed samples of MQT circuits and LintQ exports.}

\subsection{Distribution of Native Warning Patterns}

\Cref{tab:rq4-warning-patterns} summarizes the native warning records emitted on the two evaluated subject sets. Across 3,077 MQT subjects and 691 LintQ exports, \tool emits 6,337 native warning records: 5,810 for MQT and 527 for LintQ. The distribution is highly concentrated: dependency-cleanup warnings account for 5,210 records, followed by resource/register-shape warnings with 771 and measurement-readout warnings with 315. The remaining 41 records come from post-measurement state use, operand reference integrity, and classical-control dataflow.

The most frequent rule is \code{R-OUTPUT-IRRELEVANT-OP}, with 4,395 records across 168 programs, including 4,290 records in 129 MQT programs. The next most frequent are \code{R-INSUFFICIENT-CLASSICAL-BITS}, with 727 records across 727 programs, and \code{R-UNRESOLVED-DEPENDENCY-GROUP-AT-END}, with 720 records across 719 programs. Most of these records are informational: 4,316 output-irrelevance records, all 727 capacity records, and 700 unresolved-dependency records. The latter indicate a possible partial-readout context. Output-irrelevance findings are concentrated in fewer programs, while the other two patterns appear across many more programs.

LintQ exports produce warnings in six diagnostic categories, while MQT circuits produce them in three. Among these subjects, post-measurement state use, operand-reference integrity, and classical-control dataflow appear only in LintQ exports.

\noindent\textbf{\rqueue{4}: \tool reports 6,337 native warning records across the evaluated subjects, dominated by dependency-cleanup in MQT and a broader mix of dependency, resource, measurement, and control-flow patterns in LintQ exports.}

\begin{table}[!t]
\centering
\caption{Native warning records (Warn.) and programs (Prog.) with at least one warning, by rule and dataset.}
\label{tab:rq4-warning-patterns}
\setlength{\tabcolsep}{6pt}
\begin{tabular}{@{}lrrrrr@{}}
\toprule
& \multicolumn{2}{c}{MQT} & \multicolumn{2}{c}{LintQ} & \\
\cmidrule(lr){2-3}\cmidrule(lr){4-5}
Rule (abbr.) & Warn. & Prog. & Warn. & Prog. & Total Warn. \\
\midrule
\ruleid{R-OUTPUT-IRRELEVANT-OP} & 4,290 & 129 & 105 & 39 & 4,395 \\
\ruleid{R-INSUFFICIENT-CBITS} & 649 & 649 & 78 & 78 & 727 \\
\ruleid{R-UNRESOLVED-DEP-EOF} & 646 & 645 & 74 & 74 & 720 \\
\ruleid{R-MEAS-IDLE-QUBIT} & 201 & 39 & 101 & 53 & 302 \\
\ruleid{R-MEAS-ENT-PARTNER} & 24 & 2 & 70 & 27 & 94 \\
\ruleid{R-GATE-AFTER-MEAS} & 0 & 0 & 13 & 6 & 13 \\
\ruleid{R-UNUSED-QUBIT} & 0 & 0 & 44 & 42 & 44 \\
\ruleid{R-USE-MISSING-CLASSIC} & 0 & 0 & 15 & 5 & 15 \\
\ruleid{R-CONDITIONAL-UNMEAS} & 0 & 0 & 13 & 4 & 13 \\
\ruleid{R-DOUBLE-MEASURE} & 0 & 0 & 2 & 1 & 2 \\
\ruleid{R-CLASSIC-BIT-REUSE} & 0 & 0 & 11 & 4 & 11 \\
\ruleid{R-RESET-LIVE-DEPS} & 0 & 0 & 1 & 1 & 1 \\
\bottomrule
\end{tabular}
\vspace{-8pt}
\end{table}

\section{Discussion}\label{sec:discussion}

Prior bug taxonomies identify mistakes involving measurements, gates, registers, classical control, and qubit state~\cite{zhaoIdentifyingBugPatterns2021,luoComprehensiveStudyBug2022,paltenghiBugsQuantumComputing2022}. \tool checks these concerns on \qasm circuits by tracking state across operations. This design lets \tool express static rules that are more semantic than local syntax checks, but still run before simulation or hardware execution. Its dependency-based rules report, for example, measurements whose dependency partners are used later and resets with live dependency partners. To the best of our knowledge, \tool is the first \qasm-level static analyzer to report warnings for these conditions. In the reviewed samples of MQT circuits and LintQ exports, these two rules produced 56 warnings across 10 programs: 55 involving later partner use and one involving a reset. All 56 were labeled true positives, showing that the reported conditions occur in the reviewed circuits.

On the reviewed samples of MQT circuits and LintQ exports, \tool's native rules achieved an F1 of 1.0. The LintQ comparison also illustrates how circuit-level evidence can complement source-level analysis. Every warning for the four rules LintQ labels as high precision had a counterpart after mapping. Review of the unmatched warnings showed that \tool avoided 19 LintQ FPs and identified 31 TPs that LintQ missed. For example, LintQ flagged six measured qubits as unused in one circuit, even though controlled gates acted on each before measurement. \tool's compatible rule recognized the earlier gate activity and did not report those warnings. These cases show how inspecting the exported circuit can support more accurate diagnostics for particular conditions.

In MQT Bench, output-relevance findings are concentrated in relatively few programs, while insufficient classical-bit capacity and unresolved dependency groups occur across many circuits. The latter two rules report findings together in 645 MQT circuits and 55 LintQ exports. In all but one of these programs, \tool reports an informational dependency finding in a partial-readout context; in the remaining LintQ export, the classical-capacity gap does not match the number of unmeasured qubits, so the dependency finding is reported as a warning. These findings give developers information about readout capacity and which unmeasured qubits remain in dependency groups, helping them assess whether the partial readout is intended. LintQ exports exhibit a broader range of findings, including measurement, classical-control, and register issues. These results show that benchmark circuits and LintQ exports exercise different rule families, so evaluating both provides a broader view of \tool's circuit-level diagnostics. These differences can also guide the selection and design of future benchmarks that exercise a wider range of circuit-level concerns.

A warning does not necessarily indicate a defect: the reported condition may be intentional given the program's intended behavior. In the reviewed LintQ export \code{half\_adder\_c51fbb}, however, \tool reports two classical-bit reuse warnings that reveal an incorrect result. The circuit first stores the sum and carry in two classical bits, but then overwrites them with measurements of the input qubits. For input $1+1$, simulation of the exported circuit returns \code{11}, whereas the source's documented truth table specifies \code{10}. Here, \tool's warnings identify a condition that changes the program's reported result.

A dependency warning can also lead to the discovery of a defect. In the LintQ export \code{one\_qubit\_fb6117}, \tool reports that two measured qubits have a possible dependency with a third qubit used later. It also flags the gates acting on the measured qubits after measurement. Inspection of these gates revealed that the controls for the teleportation circuit's X and Z corrections are swapped. For the circuit's input state $\lvert 0\rangle$, analysis of the measurement branches shows that the receiving qubit ends in $\lvert 1\rangle$ in half the cases, instead of the expected $\lvert 0\rangle$. Other warnings may also point to defects. Confirming them requires the same kind of inspection we used in these two examples to determine whether the circuit produces its intended result.

Static analysis gives \tool a feedback point before simulation or hardware execution, where repeated shots and mutation-based testing can make execution costly~\cite{mendiluzeMuskitMutationAnalysis2021,fortunatoMutationTestingQuantum2022,usandizagaQuantumCircuitMutants2025,fortzRobustMutationAnalysis2026}. Our results show that writing and loading full traces contribute substantially to analysis time. \tool already provides compact traces that retain less state per event, reducing the amount of data written and loaded. On the 3,077 MQT circuits with completed rule passes in both modes, compact traces reduced aggregate trace storage by 73.7\% and rule-pass time by 78.0\%, while preserving the native warning records. On the 691 LintQ exports, the corresponding reductions were 61.4\% and 50.1\%, with matching native warning records. As future work, \tool could apply rules directly after trace construction and make trace writing optional, avoiding the need to write and reload traces when they are not needed. LintQ~\cite{paltenghiLintQStaticAnalysis2023} reports an average of 1.3~s per program over 7,568 Python programs. A direct runtime comparison would require corresponding inputs, comparable preprocessing, and the same hardware and measurement procedure.

These results position \tool as a complement to existing quantum testing and analysis tools. Framework analyzers remain necessary for bugs that depend on API usage, backend configuration, helper functions, or circuit construction intent. Execution-based tools remain necessary for properties that only appear through simulation, hardware behavior, noise, or output distributions. \tool bridges the gap between these approaches: it analyzes the final \qasm circuit before execution, using event traces to report QASM-visible diagnostics. The same representation also gives the community a reusable analysis layer. A grammar-backed trace could support grammar-guided test generation, trace mutation, fuzzing over circuit events, and labeled warning data for learning-based bug detectors. In this sense, \tool is not only a static analyzer, but a step toward shared infrastructure for reasoning about quantum circuits before execution.

\section{Threats to Validity}

\subsection{Internal Validity}

\textbf{I1.} Subject selection and manual labeling may introduce bias. We use stratified sampling and a written review protocol. Two models independently review the full sample, and a second author reviews 10 MQT circuits and 10 LintQ exports independently. In a first phase, reviewers identify expected warning conditions before seeing \tool's output. In a second phase, they classify reported warnings and check for missed conditions against their first-phase findings. All reviewers agree with the main author's labels on the warnings they review~\cite{wangLLMJudgeSoftwareEngineering2025}.

\textbf{I2.} The LintQ~\cite{paltenghiLintQStaticAnalysis2023,paltenghiLintQRepository2024} comparison depends on exporting Python/Qiskit programs~\cite{aleksandrowiczQiskitOpensourceFramework2019} to \qasm~\cite{crossOpenQuantumAssembly2017, OpenQASM3Broader} and mapping source operations to exported circuit operations. We reduce this risk by comparing only exports with an identified source circuit and operation map, and by manually reviewing unmatched warnings to exclude exports that omit source operations or capture incomplete circuits. Although some exports may still differ from their source programs, all the conditions checked by the LintQ-compatible rules in our comparison are observable in \qasm.

\textbf{I3.} Bugs in the parser, trace builder, rule engine, or experiment scripts may affect warning records, runtime measurements, or comparison outcomes. We reduce this risk with the Ground Truth rule-oracle set, generated trace and warning metadata, manual inspection of warning evidence during labeled review, code inspection by the authors, and GPT-5.5-assisted code audits~\cite{openaiUsingGPT55_2026} used as an additional inspection aid.

\subsection{External Validity}

\textbf{E1.} Our results may not generalize to all quantum programs because the evaluation uses MQT Bench circuits~\cite{quetschlichMQTBenchBenchmarking2023} and LintQ exports. We reduce this risk by using both benchmark circuits and LintQ exports from real-world Qiskit programs, but results may differ for other frameworks, programming languages, algorithms, or unsupported \qasm constructs.

\textbf{E2.} The MQT Bench evaluation uses the 2--90 qubit subset rather than the full benchmark range (i.e., 2--200 qubits), which may limit scalability claims for larger circuits. This subset still contains 3,155 circuits across different algorithms and qubit sizes, while larger benchmark circuits have limited near-term execution utility because many exceed practical hardware and simulation budgets~\cite{fortunatoMutationTestingQuantum2022, fortunatoProbabilisticConditionDecision2026}.

\subsection{Construct Validity}

\textbf{C1.} As discussed in \Cref{sec:discussion}, warning records do not necessarily correspond to confirmed program defects: a reported condition may be intentional given the program's purpose. In \rqueue{3}, we evaluate whether reported and missed warning conditions are supported by the circuit. In \rqueue{4}, we report warning distributions rather than bug counts.

\textbf{C2.} \tool observes only the information preserved in exported \qasm circuits, not framework API calls, backend configuration, ignored return values, or circuit-construction intent. We reduce this risk by limiting the LintQ compatibility study to \qasm-observable rules and by reporting native \tool findings as circuit-level diagnostics.

\textbf{C3.} \tool uses dependency groups as a conservative abstraction of possible qubit state dependence, not as a proof of physical entanglement. We reduce this risk by reporting dependency-based findings as static diagnostics with trace evidence and by manually validating sampled warnings rather than treating dependency evidence as proof of a defect.

\section{Related Work}\label{sec:rw}

Prior work on quantum static analysis and code smells includes analyses of framework programs and circuit representations. LintQ~\cite{paltenghiLintQStaticAnalysis2023} analyzes Qiskit/Python programs through quantum abstractions, QChecker~\cite{zhaoQCheckerDetectingBugs2023} detects Qiskit bug patterns from AST and function-call information, and QSmell~\cite{qihongchenSmellyEightEmpirical2023} identifies maintainability smells using circuit and source information. These approaches can use framework context that may not survive circuit export. We compare with LintQ because its \qasm-observable warnings can be mapped to exported circuits. QChecker also includes circuit-related checks, while QSmell primarily targets maintainability smells. QStatic~\cite{behlerStaticAnalysisTransformation2025} uses srcML for \qasm analysis and refactoring, but its released implementation requires marked-up inputs~\cite{qstaticRepository}, making it impractical to analyze large programs or datasets without an automated converter. \tool directly parses supported \qasm and builds a stateful event trace that records qubit lifetimes, measurement status, classical storage, and dependency groups. QCPG~\cite{kaulUniformRepresentationClassical2023} models quantum and classical dataflow in a property graph and checks patterns such as output-irrelevant operations. \tool also checks output relevance and uses its tracked state for dependency-based diagnostics, such as resets with live dependency partners.

Execution-based quantum testing includes differential testing~\cite{wangQDiffDifferentialTesting2021}, metamorphic testing~\cite{paltenghiMorphQMetamorphicTesting2022,abreuMetamorphicTestingOracle2022}, mutation testing~\cite{mendiluzeMuskitMutationAnalysis2021}, runtime assertions over program states~\cite{huangStatisticalAssertionsValidating2019,liProjectionbasedRuntimeAssertions2020}, and property-based testing~\cite{honarvarPropertybasedTestingQuantum2020,pontolilloQuCheckPropertybasedTesting2025}. These techniques expose failures through execution, while \tool reports static circuit diagnostics before simulation or hardware execution.

Static entanglement analysis~\cite{xiaStaticEntanglementAnalysis2023} builds entanglement graphs across Q\# operation calls. \tool tracks dependencies between qubits in \qasm circuit events, enabling rules that flag measurement and reset patterns involving related qubits and report the trace evidence behind each warning. QMon~\cite{maQMonMonitoringExecution2025} is an execution-based approach that instruments circuits with mid-circuit measurements and resets to monitor execution and localize bugs.

\section{Conclusion}

We presented \tool, a static analyzer that uses an \qasm grammar to parse supported circuits into a structured representation. Its event traces track qubit state, classical storage, and dependencies across operations, allowing the same rules to analyze circuits from different frameworks and report evidence that developers can inspect before execution. To the best of our knowledge, it is the first \qasm static analyzer to report warnings for measurements whose dependency partners are used later and resets with live dependency partners. Its native rules also refine established checks using the tracked state. In the reviewed samples of MQT circuits and LintQ exports, native rules achieved an F1 of 1.0 for warning conditions. LintQ-compatible rules matched all warning records for rules tagged as high precision by LintQ and identified 31 true positives missed by LintQ, while avoiding 19 LintQ false positives. The differences in warning distributions between the evaluated benchmark circuits and LintQ exports from real-world programs can guide the selection and design of future benchmarks. The two examples show how \tool warnings can reveal defects or direct developers to suspicious operations. On the measured circuits, median trace-generation and rule-pass times were each below one second in both datasets. Compact traces further reduced storage and rule-pass costs without changing the compared native warning records. These results position \tool as a practical complement to framework analyzers and execution-based testing. Its grammar and event traces could also support future work on test generation and fuzzing.

\section*{Data Availability}
Our experimental scripts and data are publicly available on Zenodo~\cite{qgram_zenodo_2026}.
\clearpage
\bibliographystyle{IEEEtran}
\bibliography{references}

\end{document}